\documentclass[11pt]{article}

\usepackage[a4paper,margin=1.05in]{geometry}
\usepackage{amsmath,amssymb,amsthm,mathtools}
\usepackage[expansion=false]{microtype}
\usepackage[hidelinks]{hyperref}
\usepackage{tikz}

\def\beq#1#2\eeq{%
        \begin{equation}%
        \label{#1}%
            #2%
        \end{equation}%
   }

\newtheorem{theorem}{Theorem}[section]
\newtheorem{proposition}[theorem]{Proposition}
\newtheorem{lemma}[theorem]{Lemma}
\newtheorem{corollary}[theorem]{Corollary}
\theoremstyle{definition}
\newtheorem{definition}[theorem]{Definition}
\newtheorem*{definition*}{Definition}
\theoremstyle{remark}
\newtheorem{remark}[theorem]{Remark}

\newcommand{\R}{\mathbb R}
\newcommand{\RP}{\mathbb{RP}}
\newcommand{\PGL}{\operatorname{PGL}}
\newcommand{\GL}{\operatorname{GL}}
\newcommand{\Span}{\operatorname{span}}
\newcommand{\tr}{\operatorname{tr}}
\newcommand{\diag}{\operatorname{diag}}
\newcommand{\relint}{\operatorname{relint}}
\newcommand{\cA}{\mathcal A}
\newcommand{\cR}{\mathcal R}

\newcommand{\cG}{\mathcal G}

\title{\texorpdfstring{{Finiteness theorem for the irreducible real \(\vee\)-systems}}{Finiteness theorem for the irreducible real V-systems}}

\author{Martin de Borbon \and Alexander P. Veselov}
\date{}

\begin{document}
\maketitle

\begin{abstract}
The \(\vee\)-systems are special vector configurations arising in the theory of logarithmic Frobenius structures and generalising Coxeter root systems. Their classification remains an open problem. We prove that in every fixed rank \(d\geq3\) there are only finitely many irreducible real \(\vee\)-systems up to projective equivalence. We also prove the infinitesimal projective rigidity of their underlying vector configurations. The proof in arbitrary rank is based on the finiteness and rigidity results in rank three.
\end{abstract}



\section{Introduction}

 One of the most important developments in geometry of the last few decades was the creation of the theory of Frobenius manifolds.  Inspired by the work of physicists on 2D topological quantum field theory, Boris Dubrovin initiated the theory of Frobenius manifolds in his foundational paper \cite{D1}. Frobenius manifolds provide a bridge between geometry, topology and mathematical physics, linking quantum cohomology, singularity theory and integrable systems.

There are several variations of the notion of the Frobenius manifolds, but 
at the core of them lies the equation, which Dubrovin called the {\it Witten--Dijkgraaf--Verlinde--Verlinde (WDVV) equation}, describing the associativity of the algebras parametrised by the third derivatives $F_{ijk}:=\frac{\partial^3 F}{\partial x^i \partial x^j \partial x^k}$ of a function $F(x), \,x \in \R^d$, called the {\it prepotential}. In the generality of this paper one also needs a vector field $e=a^k(x)\partial_k$ to define the corresponding bilinear form $g_{ij}(x)=a^k(x)F_{ijk}(x)$ (assumed to be non-degenerate) and the structure constants $C_{ij}^k(x)=F^k_{ij}(x)=g^{kl}(x)F_{lij}(x).$ The WDVV equation is the associativity condition of the corresponding commutative algebras with $e_i e_j=C_{ij}^k(x) e_k$:
\beq{WDVV}
F_{ij}^m(x)F_{mk}^l(x)=F_{ip}^l(x)F_{jk}^p(x),
\eeq
which is an overdetermined system of nonlinear third-order partial differential equations on the prepotential $F(x^1,\dots, x^d).$

In the first non-trivial case $d=3$ Dubrovin found (under some additional assumptions) that the WDVV equation has only 3 polynomial solutions, which can be remarkably linked with the 3 symmetry groups of Platonic solids (and with the related Saito structures on the corresponding orbit spaces \cite{D3}). He conjectured that in any dimension $d>2$  such solutions are in one-to-one correspondence with the Coxeter groups, which was proved by Hertling \cite{Hert}.

Interestingly enough, the theory of the logarithmic solutions of the WDVV equation of the form
\beq{log}
F(x)=\sum_{\alpha \in \mathcal A} (\alpha,x)^2 \log (\alpha,x)^2 
\eeq
(originated from Seiberg-Witten work on the $N=2$ SUSY Yang-Mills theory \cite{MMM}) turned out to be much richer and led to the notion of the \(\vee\)-systems introduced by the second author in \cite{V1, V2}.
The \(\vee\)-systems $\mathcal A$ are (co)vector configurations satisfying certain geometric conditions, which guarantee that the corresponding function (\ref{log})
satisfies the WDVV equation (\ref{WDVV})  (see the next section for details).
They form a class of intriguing extensions of the Coxeter configurations, which is closed under the restriction procedure \cite{FV1, FV2}.
There is a remarkable ``almost duality'' between polynomial and logarithmic solutions of the WDVV equations discovered by Dubrovin \cite{D2}, but it leads only to Coxeter configurations.

In spite of the numerous efforts \cite{CV, F, FV1, FV2, FV3, LST, PS, StedSt, SV}, the classification of the \(\vee\)-systems remains one of the most important open problems in the theory of Frobenius manifolds. Since in dimension 2 any spanning configuration of pairwise non-proportional vectors is a \(\vee\)-system, the problem starts from dimension 3, where all known examples were catalogued in \cite{SV}.

Substantial progress was made recently in \cite{dBPV}, where it was proved  that the corresponding line arrangements in the projective plane are simplicial and that the catalogue \cite{SV} is complete among the irreducible \(\vee\)-systems in \(\R^3\) with up to 27 vectors.

In this paper we prove the following finiteness theorem for the irreducible real \(\vee\)-systems.

\begin{theorem}\label{thm:main}
 Up to projective equivalence, for any \(d\geq3\) there are only finitely many irreducible real \(\vee\)-systems of rank \(d\). Moreover, the underlying vector configurations of these systems are infinitesimally projectively rigid.
\end{theorem}

The restriction to irreducible systems of rank at least three is essential: in rank two any simple spanning covector configuration is a \(\vee\)-system. By taking direct sums with rank-one systems one obtains infinitely many projective classes of reducible systems in every rank \(d\geq3\). In rank three, the description in \cite{dBPV} of the systems within each projective class by the relative interior of a polytope shows that there are only finitely many families.

 We first prove the theorem in rank three. Using Melchior's inequality \cite{Hirzebruch}, we establish the bound \(t_2\leq3n-3\) on the number \(t_2\) of double points of the associated simplicial arrangement of \(n\) lines. Together with a theorem of Panov and Tahar \cite{PanovTahar}, this implies that only finitely many matroids occur. We then prove infinitesimal projective rigidity of the configurations (for the known rank-three examples this was established in \cite{SV}). In fact, every real realisation of the matroid of an irreducible rank-three \(\vee\)-system is infinitesimally projectively rigid, which is of independent interest in connection with the rigidity problem for simplicial line arrangements \cite{Cuntz}. Finiteness of the projective classes follows from semialgebraicity of the realisation spaces.

 In Section~\ref{sec:higher-rank} we use the rank-three results to treat arbitrary rank. The restriction procedure of \(\vee\)-systems from \cite{FV1,FV2} leads to a bound on the number of vectors in each rank, while the infinitesimal rigidity argument extends by applying the rank-three incidence result to suitable three-dimensional subsystems.

\section{\texorpdfstring{\(\vee\)}{V}-systems: definition and known results}

Let $V$ be a real vector space and  $\mathcal{A}\subset V^*$ be a
finite set of pairwise non-collinear vectors in the dual space $V^*$ (covectors) spanning $V^*$. To such a set one can
associate the following positive definite {\it canonical form} $G_{\mathcal A}$ on
$V$:
\begin{equation}
\label{GEC} 
G_{\mathcal A}(x,y)=\sum_{\alpha\in\mathcal{A}}\alpha(x)\alpha(y),\,\,  x,y\in V,
\end{equation}
which establishes the isomorphism
$
\varphi_{\mathcal A}: V \rightarrow V^*.
$
Define $\alpha^\vee = \varphi_{\mathcal A}^{-1}(\alpha)$ as the corresponding inverse image of $\alpha \in \mathcal A$
(which, because of the choice of the canonical form, is a complicated function of all $\alpha \in \mathcal A$).

\begin{definition*} \cite{V1,V2}
The set $\mathcal{A}$ is called a $\vee$-{\it system} if the following $\vee$-{\it conditions} \begin{equation}
\label{vee}
\sum\limits_{\beta \in \Pi \cap \mathcal {A}}
\beta(\alpha^\vee)\beta^\vee=\nu \alpha^{\vee}
\end{equation}
are satisfied for any $\alpha \in \mathcal{A}$ and any two-dimensional plane $\Pi \subset V^*$ containing $\alpha$
 and for some $\nu$, which may depend on $\Pi$ and $\alpha.$ If $\Pi$ contains more than 2 covectors from $\mathcal A$, then (\ref{vee}) implies that $\nu$ does not depend on $\alpha \in \Pi\cap\mathcal A$
and, with $\Pi^\vee=\varphi_{\mathcal A}^{-1}(\Pi)$,
\begin{equation}
\label{vee1}
\Bigl(\sum\limits_{\beta \in \Pi \cap \mathcal {A}}
\beta^\vee \otimes \beta\Bigr)\Big|_{\Pi^\vee} = \nu(\Pi)\operatorname{Id}_{\Pi^\vee}.
\end{equation}
If $\Pi$ contains only two covectors from $\mathcal A$, say $\alpha$ and $\beta,$ then (\ref{vee}) implies that
\begin{equation}
\label{vee2} 
G_{\mathcal A}(\alpha^{\vee}, \beta ^{\vee})=0.
\end{equation}
\end {definition*}

Let  $\Delta=\Delta_\mathcal A:=\cup_{\alpha\in \mathcal A}H_\alpha$, where $H_\alpha\subset V$ is the hyperplane $\alpha(x)=0$, be the {\it associated arrangement}
of hyperplanes and let $\Sigma=\Sigma_\mathcal A:=V\setminus \Delta$ be its complement.

The $\vee$-conditions are equivalent to the flatness of the {\it Dubrovin connection}
\begin{equation}\label{veecon}
	\nabla^\vee_\xi=\partial_\xi - \kappa\sum_{\alpha\in {\mathcal A}}\frac{\alpha(\xi)}{\alpha(x)}\alpha^\vee \otimes \alpha, \quad x \in \Sigma,
\end{equation}
for any nonzero value of the parameter $\kappa\in\R$, and guarantee that the corresponding function
$
F(x)=\sum_{\alpha \in \mathcal A} \alpha(x)^2 \log (\alpha(x))^2, \,\, x \in  \Sigma
$
with $e=E:=x^k\partial_k$ being Euler vector field, satisfies the WDVV equation (\ref{WDVV}) (see \cite{V1,V2}). 

In \cite{FV1,FV2} it was shown that the restriction of a $\vee$-system $\mathcal A$ to the  subspace defined by a subset $\mathcal B\subset \mathcal A$ is also a $\vee$-system, so the $\vee$-systems can be considered as an extension of the class of the Coxeter root systems closed under this operation.

The examples of $\vee$-systems include all two-dimensional systems, 
Coxeter root systems and their special deformations \cite{V1}.
In particular, we have the following multi-parametric families of deformations of the root systems of type $A$ and $B$ found in \cite{CV}:
\begin{equation}\label{a}
\mathfrak
{A}_n(c)=\{\sqrt{c_ic_j}(e_i-e_j),\quad 0\le i<j\le n\},
\end{equation}
\begin{equation}\label{bc}
\mathfrak{B}_n(c)= \{\sqrt{c_ic_j}(e_i \pm e_j), \,\,\,   1\le i<j\le n, \, \, \,\,\, \sqrt{2 c_i(c_i + c_0)}e_i, \,\,\,   i=1,\ldots ,n\},
\end{equation}
where $c_0, c_1,\dots, c_{n}$ are arbitrary positive
parameters, but the full classification of $\vee$-systems remains a very challenging open problem.

By introducing on $V$ the Euclidean structure using the canonical form $G_{\mathcal A}$, we can reduce this problem to the classification of the Euclidean $\vee$-systems  in \(\R^d\) (see \cite{FV2}).

We will use the notation of \cite{dBPV} and regard the elements of \(\R^d\) as column vectors with the
standard inner product \((x,y)=x^{\mathsf T}y\).

\begin{definition*}
A {\it Euclidean \(\vee\)-system} in \(\R^d\) is a finite set
\(\cA=\{\alpha_1,\ldots,\alpha_n\}\subset\R^d\setminus\{0\}\)
of pairwise non-proportional vectors satisfying the following conditions:
\begin{enumerate}
\item[(V1)] The rank-one operators \(x\mapsto(\alpha,x)\alpha\) sum to the identity:
$
\sum_{\alpha\in \cA} \alpha\alpha^{\mathsf T}=I,
$
\item[(V2)] If \(E\subset\R^d\) is a two-plane containing more than two vectors of \(\cA\), then
\[
\sum_{\alpha\in \cA\cap E}\alpha\alpha^{\mathsf T}=\nu_EP_E
\]
for some \(\nu_E>0\), where \(P_E\) denotes orthogonal projection onto \(E\),
\item[(V3)] If a two-plane contains exactly two vectors \(\alpha_i,\alpha_j\) of \(\cA\), then \((\alpha_i,\alpha_j)=0\). 
\end{enumerate}
\end{definition*}

The latest substantial progress on the classification problem of the $\vee$-systems was made in \cite{dBPV}, where a correspondence was established between
Euclidean \(\vee\)-systems and real polyhedral K\"ahler arrangements \cite{Panov}.
This correspondence led to a description of the moduli space of Euclidean \(\vee\)-systems in a fixed projective class as the relative interior of a polytope and
implied that the hyperplane arrangement associated with a Euclidean \(\vee\)-system is simplicial.

Rank three plays a central role in the proof. All the rank-three examples of  irreducible \(\vee\)-systems known so far were described in \cite{FV2} and catalogued in \cite{SV}.  In \cite{dBPV} it was shown that this catalogue is complete for the irreducible \(\vee\)-systems with up to 27 vectors.

Because of the results of \cite{dBPV}, our problem is related to the classification of the simplicial line arrangements initiated by Gr\"unbaum \cite{grunbaum}. The Gr\"unbaum catalogue of the known cases, which was recently updated in \cite{CEL}, contains three infinite families  and \(95\) known sporadic simplicial arrangements.
The catalogue is known to be complete for arrangements with at most \(27\)
lines \cite{Cuntz1}, but it is not known whether the full list of sporadic examples is complete, or even whether it is finite.

In this paper we will prove that for the irreducible real \(\vee\)-systems of any rank $d\geq 3$ there are only finitely many corresponding projective classes. In dimension 3 the known list \cite{FV2,SV} consists of 17 projective classes, but we cannot claim yet that it is complete.

\section{Vector configurations, matroids and real line arrangements}\label{sec:duality}

A \emph{vector configuration} in \(\R^d\) is a finite subset
\(\cA\subset\R^d\). It is \emph{simple} if no two vectors in
\(\cA\) are proportional, and \emph{spanning} if
\(\Span(\cA)=\R^d\). Throughout the paper, we assume that \(\cA\) is simple
and spanning.

The vector configuration \(\cA\) is \emph{reducible} if there is a non-trivial
direct sum decomposition
\(\R^d=P\oplus Q\) such that
\(\cA=(\cA\cap P)\cup(\cA\cap Q)\); otherwise it is
\emph{irreducible}. 

For \(0\neq\alpha\in\R^d\), we write \([\alpha]\in\RP^{d-1}\) for the point
represented by the one-dimensional subspace \(\R\alpha\subset\R^d\). The
\emph{projectivisation} of \(\cA\) is the point configuration
\(\mathbb P(\cA)=\{[\alpha]:\alpha\in\cA\}\subset\RP^{d-1}\).
Two vector configurations \(\cA\) and \(\mathcal B\) are
\emph{projectively equivalent} if some \(g\in\PGL(d,\R)\) satisfies
\(g\,\mathbb P(\cA)=\mathbb P(\mathcal B)\).

We will use the terminology of the theory of matroids following mainly Oxley \cite{Oxley}.

A {\it matroid} $M$ is a pair $(X,\mathcal{I})$, where $X$ is a finite set
and $\mathcal{I}$ is a non-empty collection of subsets $\mathit{S}$ of $X$ (called the {\it independent sets} of $M$) such that
\begin{itemize}
\item For any $\mathit{S}$$\in\mathit{\mathcal{I}}$, any $\mathit{S}{}^{'}\subset\mathit{S}$
one has $\mathit{S}^{'}\in\mathcal{I}$
\item If $A, B\in\mathcal{I}$, $|A|=|B|+1$ then $\exists x\in A\setminus B$
such that $B\cup\{x\}\in\mathcal{I}$. 
\end{itemize}

The {\it rank} of the matroid $M$ is defined as $r\left(M\right)=\max_{I\in\mathcal{I}}|I|.$
More generally, the rank of a subset $S \subset X$ is defined as $r\left(S\right)=\max\{|I|: I\in\mathcal{I},\ I \subseteq S\}.$

The number of matroids up to isomorphism grows very rapidly with $n = |X|.$ The following table shows the number of rank-three matroids on $n$ elements for small $n$ (see \cite{YM}).

\medskip

\begin{flushleft}
\begin{tabular}{|c|c|c|c|c|c|c|c|c|c|c|}
\hline 
$n$ & 3 & 4 & 5 & 6 & 7 & 8 & 9 & 10 & 11 & 12\tabularnewline
\hline 
\hline 
number of matroids & 1 & 4 & 13 & 38 & 108 & 325 & 1275 & 10037 & 298491 & 31899134\tabularnewline
\hline 
\end{tabular}
\par\end{flushleft}

\medskip

Most important for us is the following class of vector matroids.

Let $\cA=\{\alpha_1,\dots, \alpha_n\}$ be a vector configuration in \(\R^d\), where we have chosen some labelling of the vectors $i\mapsto\alpha_i, \, i \in [n]:=\{1,\ldots,n\}, \, \alpha_i\in \cA.$ Then the corresponding \emph{vector matroid} is defined as the pair $M(\cA)=(X, \mathcal{I}),$ where $X=\cA$ (which can be identified with $[n]$) and $\mathcal{I}$ is
the collection of all subsets $S=\{j_1,\dots, j_k\} \subset [n]$ for which the vectors $\alpha_{j_1},\dots, \alpha_{j_k}$ are linearly independent over $\mathbb R.$

We say that \(\cA\) is a (real) \emph{realisation} of \(M=M(\cA)\).
Different choices of labelling of vectors in $\cA$ give isomorphic matroids, and the isomorphism
class of \(M(\cA)\) depends only on the projective equivalence class of
\(\mathbb P(\cA)\).
The vector configuration \(\cA\) is irreducible
if and only if its vector matroid \(M(\cA)\) is \emph{connected}; see
\cite[Section~4.1, Exercise~7]{Oxley}.

The vector matroids form the class of {\it realisable matroids.}
The realisability problem for matroids is known to be NP-hard \cite{R-GZ}.

Define
a \emph{rank-two flat} of \(M(\cA)\) as a maximal subset \(F\subset[n]\)
such that \[E_F:=\Span\{\alpha_i:i\in F\}\]
has dimension two. We call
\(F\) \emph{double} if \(|F|=2\) and \emph{multiple} if \(|F|\geq3\).

In rank three, the projective configuration \(\mathbb P(\cA)\) has the \emph{dual line arrangement}
\(\Delta_{\cA}=\{L_i\}_{i=1}^n\), where
\(L_i=\mathbb P(\alpha_i^\perp)\subset\RP^2\). Under projective duality, a flat \(F\) corresponds to the vertex
\(\mathbb P(E_F^\perp)\) of \(\Delta_{\cA}\), whose multiplicity is
\(|F|\). A vertex of \(\Delta_{\cA}\) is double if its multiplicity is \(2\) and multiple if its multiplicity is \(\geq 3\).
Two line arrangements in \(\RP^2\) are \emph{combinatorially equivalent} if they induce isomorphic cell decompositions of \(\RP^2\), see \cite{PanovTahar}. 

\begin{proposition}\label{lem:combinatorial-matroid}
The combinatorial equivalence class of the line arrangement \(\Delta_{\cA}\) determines the vector matroid \(M(\cA)\) up to isomorphism.
\end{proposition}

\begin{proof}
At a vertex incident with \(m\) lines, the cell decomposition determines the cyclic order of the \(2m\) edges around it, up to reversal. Pairing edges \(m\) positions apart and continuing these pairings recovers the supporting lines. Hence the cell decomposition determines which triples of lines are concurrent, or equivalently, which triples of vectors of \(\cA\) are linearly dependent. These triples determine \(M(\cA)\) up to isomorphism.
\end{proof}

For a projective line arrangement, let \(t_r\) denote the number of vertices
of multiplicity \(r\).
A projective line arrangement is \emph{simplicial} if every connected component of its complement in \(\RP^2\) is a triangle.
The following result is classical; see, for example, \cite[\S1.1]{Hirzebruch}.

\begin{proposition}[Melchior's inequality]\label{lem:euler-inequality}
	Let \(\Delta\) be an arrangement of \(n\geq3\) projective lines in \(\RP^2\), not all through one point. Then
	\begin{equation}\label{eq:euler-inequality}
		t_2\geq3+\sum_{r\geq4}(r-3)t_r,
	\end{equation}
	with equality if and only if \(\Delta\) is simplicial.
\end{proposition}

\begin{proof}
	Let \(f_0,f_1,f_2\) be the numbers of vertices, edges and faces of the induced cell decomposition. Since \(\Delta\) is not a pencil, every line contains at least two vertices, so \(f_1=\sum_{r\geq2}rt_r\).
	Euler's formula gives \(f_0-f_1+f_2=1\), while every face has at least three sides, hence \(3f_2\leq2f_1\), with equality if and only if every face is a triangle. Therefore
	\begin{equation*}
		3\leq3f_0-f_1=\sum_{r\geq2}(3-r)t_r ,
	\end{equation*}
	which gives \eqref{eq:euler-inequality}. Equality holds precisely when \(3f_2=2f_1\), that is, when \(\Delta\) is simplicial.
\end{proof}

\begin{proposition}\label{lem:incidence}
	Let \(S\subset\RP^2\) be a finite non-collinear set. Then there is a point \(p\in S\) lying on two distinct lines determined by \(S\), each containing exactly two or three points of \(S\).
\end{proposition}

\begin{proof}
	If all but one point of \(S\) lie on a line, the exceptional point lies on at least two lines containing exactly two points of \(S\). Otherwise dualise \(S\) to a line arrangement \(\Delta\), which is neither a pencil nor a near-pencil (all but one line concurrent). A line determined by \(S\) containing exactly \(r\) points becomes a vertex of multiplicity \(r\).

	For a vertex \(v\) of \(\Delta\), let \(m(v)\) be its multiplicity. By Proposition~\ref{lem:euler-inequality},
	\begin{equation}\label{eq:line-charge}
		3
		\leq
		\sum_v(3-m(v))
		=
		\sum_{\ell\in\Delta}c(\ell),
		\qquad
		c(\ell)=\sum_{v\in\ell}\left(\frac3{m(v)}-1\right).
	\end{equation}
	By \eqref{eq:line-charge}, there is a line \(\ell\) with \(c(\ell)>0\).
	Such a line must contain a double vertex. Since \(\Delta\) is neither
	a pencil nor a near-pencil, \(\ell\) contains at least two further
	vertices, at least one of which must have multiplicity at most three.
	Indeed, a line with exactly one double vertex and at least two other
	vertices, all of multiplicity at least four, satisfies
	\(c(\ell)\leq\frac12-\frac14-\frac14=0\).
	Dualising back proves the claim.
\end{proof}

\section{Length relations for rank-three Euclidean \texorpdfstring{\(\vee\)}{V}-systems}\label{sec:linear-constraints}

In the rank-three case we will use the following conditions on the length of vectors in Euclidean \(\vee\)-systems, which can be extracted from \cite[Theorem~1.1]{dBPV}.

Let \(\cA\subset\R^3\) be a Euclidean \(\vee\)-system with associated line arrangement \(\Delta_{\cA}=\{L_1,\ldots,L_n\}\). Set \(a_i=|\alpha_i|^2\), and write \(a=(a_1,\ldots,a_n)^{\mathsf T} \in \R^n\).

\begin{theorem}\label{prop:dBPV-squared-lengths}
Let \(\sigma_i\) be the number of multiple points on \(L_i\) and
let \(C=(C_{ij}) \in \operatorname{Mat}_n(\mathbb{Z})\) be defined by
\[
C_{ii}=\sigma_i-1,
\qquad
C_{ij}=\begin{cases}
1,& L_i\cap L_j\text{ is a double point},\\
0,& L_i\cap L_j\text{ is a multiple point},
\end{cases}
\quad i\neq j.
\]
Then the following system of \(n+1\) equations in \(n\) variables is satisfied
\begin{equation}\label{eq:squared-length-linear}
Ca=\mathbf 1,
\qquad
\sum_i a_i=3,
\end{equation}
where \(\mathbf{1}=(1,\ldots,1)^{\mathsf T}\).
Moreover, if \(\cA\) is irreducible then
\begin{equation}\label{eq:squared-length-inequalities}
0<a_i<1
\quad\text{for every }i,
\qquad
\sum_{i:p\in L_i}a_i<2
\quad\text{for every multiple point }p.
\end{equation}
\end{theorem}

We provide here a direct proof based on the following lemma, which also establishes some identities used in Section~\ref{sec:rigidity}.

For a multiple flat \(F\), write \(P_F = P_{E_F}\) for the orthogonal projection onto the plane \(E_F\) and \(\nu_F=\nu_{E_F}\), where \(\nu_{E_F}\) is as in \textup{(V2)}.
For each \(i\), let \(\cG_i\) be the set of multiple flats containing \(i\) and let \(D_i=\{k:\{i,k\}\text{ is a double flat}\}\).

\begin{lemma}\label{lem:star}
The following equations are satisfied:
\begin{equation}\label{eq:star}
\sum_{F\in\cG_i}\nu_F P_F
+
\sum_{k\in D_i}\alpha_k\alpha_k^{\mathsf T}
=
I+(\sigma_i-1)\alpha_i\alpha_i^{\mathsf T}
\end{equation}
and
\begin{equation}\label{eq:star-scalar}
\sum_{F\in\cG_i}\nu_F=1+(\sigma_i-1)a_i.
\end{equation}
\end{lemma}

\begin{proof}
Every \(k\neq i\) lies with \(i\) in exactly one rank-two flat. Summing (V2) over \(F\in\cG_i\) therefore produces \(\alpha_k\alpha_k^{\mathsf T}\) once for each \(k\neq i\) outside \(D_i\), and \(\alpha_i\alpha_i^{\mathsf T}\) exactly \(\sigma_i = |\cG_i|\) times. Adding the terms with \(k\in D_i\) and using (V1) gives \eqref{eq:star}. Applying \eqref{eq:star} to \(\alpha_i\), and using \(P_F\alpha_i=\alpha_i\) together with \((\alpha_k,\alpha_i)=0\) for \(k\in D_i\) by (V3), gives \eqref{eq:star-scalar}.
\end{proof}

\begin{proof}[Proof of Theorem~\ref{prop:dBPV-squared-lengths}]
Taking traces in \eqref{eq:star}, with \(\tr P_F=2\), and substituting \eqref{eq:star-scalar} gives
\begin{equation}\label{eq:squared-length-row}
(\sigma_i-1)a_i+\sum_{k\in D_i}a_k=1.
\end{equation}
Equation~\eqref{eq:squared-length-row} is the \(i\)-th row of \(Ca = \mathbf{1}\) in \eqref{eq:squared-length-linear}. The trace of (V1) gives \(\sum_ia_i=3\).

For the strict inequalities, suppose that \(\cA\) is irreducible. We have \(a_i>0\). Applying (V1) to \(\alpha_i\) and taking the inner product with \(\alpha_i\) gives
\begin{equation}\label{eq:wi-bound-identity}
a_i=a_i^2+\sum_{j\neq i}(\alpha_i,\alpha_j)^2.
\end{equation}
By \eqref{eq:wi-bound-identity}, \(a_i\leq1\). If \(a_i=1\), the same identity shows that \(\alpha_i\) is orthogonal to every other vector of \(\cA\), and the decomposition \(\R^3=\R\alpha_i\oplus\alpha_i^\perp\) contradicts irreducibility.

A multiple point \(p\) is the vertex dual to a multiple flat \(F\), and the lines through \(p\) are the \(L_i\) with \(i\in F\). Taking traces in (V2) gives \(\sum_{i\in F}a_i=2\nu_F\). For a unit vector \(e\in E_F\), (V1) and (V2) give
\begin{equation}\label{eq:nu-upper-bound}
1=\sum_j(\alpha_j,e)^2=\nu_F+\sum_{j\notin F}(\alpha_j,e)^2.
\end{equation}
By \eqref{eq:nu-upper-bound}, \(\nu_F\leq1\). If \(\nu_F=1\), the same identity shows that every \(\alpha_j\) with \(j\notin F\) is orthogonal to \(E_F\), and the decomposition \(\R^3=E_F\oplus E_F^\perp\) contradicts irreducibility. Hence \(\sum_{i\in F}a_i<2\).
\end{proof}

\section{Finiteness of rank-three $\vee$-matroids}

\begin{definition}\label{def:vee-matroid}
	A simple rank-three matroid \(M\) is a \emph{\(\vee\)-matroid} if it is isomorphic to the vector matroid of a Euclidean \(\vee\)-system in \(\R^3\).
\end{definition}

In this section we prove the following result. 

\begin{theorem}\label{prop:finite-matroids}
	There are only finitely many isomorphism classes of connected \(\vee\)-matroids.
\end{theorem}

We start with the following linear bound for the number of double points.

\begin{proposition}\label{prop:t2-bound}
Let \(\cA=\{\alpha_1,\ldots,\alpha_n\}\subset\R^3\) be
a simple and spanning vector configuration satisfying \textup{(V3)}.
Then its dual line arrangement \(\Delta_{\cA}\) satisfies
\begin{equation}\label{eq:t2bound}
t_2\leq 3n-3.	
\end{equation}
\end{proposition}

\begin{proof}
Since \(\cA\) spans \(\R^3\), the arrangement \(\Delta_{\cA}\) is not a pencil.
Let \(d_i\) be the number of double points on \(L_i\), so 
\begin{equation}\label{eq:t2}
	\sum_i d_i=2t_2 .
\end{equation}

By (V3), all lines meeting \(L_i\) at double points pass through \(p_i=[\alpha_i]\). Thus when \(d_i\geq4\), \(p_i\) is a vertex of multiplicity at least \(d_i\).
The \(p_i\) are pairwise distinct, so Melchior's inequality (Proposition~\ref{lem:euler-inequality}) gives
\begin{equation}\label{eq:double-point-excess}
\sum_{d_i\geq4}(d_i-3)
\leq
\sum_{r\geq4}(r-3)t_r
\leq
t_2-3.
\end{equation}
Using \eqref{eq:t2} and \eqref{eq:double-point-excess}, we obtain
\begin{equation}\label{eq:double-point-count}
2t_2
=\sum_i d_i
\leq 3n+\sum_{d_i\geq4}(d_i-3)
\leq 3n+t_2-3.
\end{equation}
Rearranging \eqref{eq:double-point-count} proves \eqref{eq:t2bound}.
\end{proof}

By \cite[Theorem~1.6]{dBPV}, the line arrangement \(\Delta_{\cA}\) associated with any irreducible rank-three \(\vee\)-system \(\cA\) is simplicial.
We use the notation for the three infinite families of simplicial line arrangements from Gr\"unbaum's list \cite{grunbaum}:
\(\mathcal R(0)\) consists of the near-pencils \(\cA(n,0)\), \(n\geq3\), in which \(n-1\) lines pass through one point; \(\mathcal R(1)\) consists of the arrangements \(\cA(2m,1)\), \(m\geq3\), formed by the \(m\) side lines and \(m\) symmetry axes of a regular \(m\)-gon (see Figure~\ref{fig:families}). The third family \(\mathcal R(2)\) consists of the arrangements \(\cA(4m+1,1)\), \(m\geq2\), obtained from \(\cA(4m,1)\) by adjoining the line at infinity.

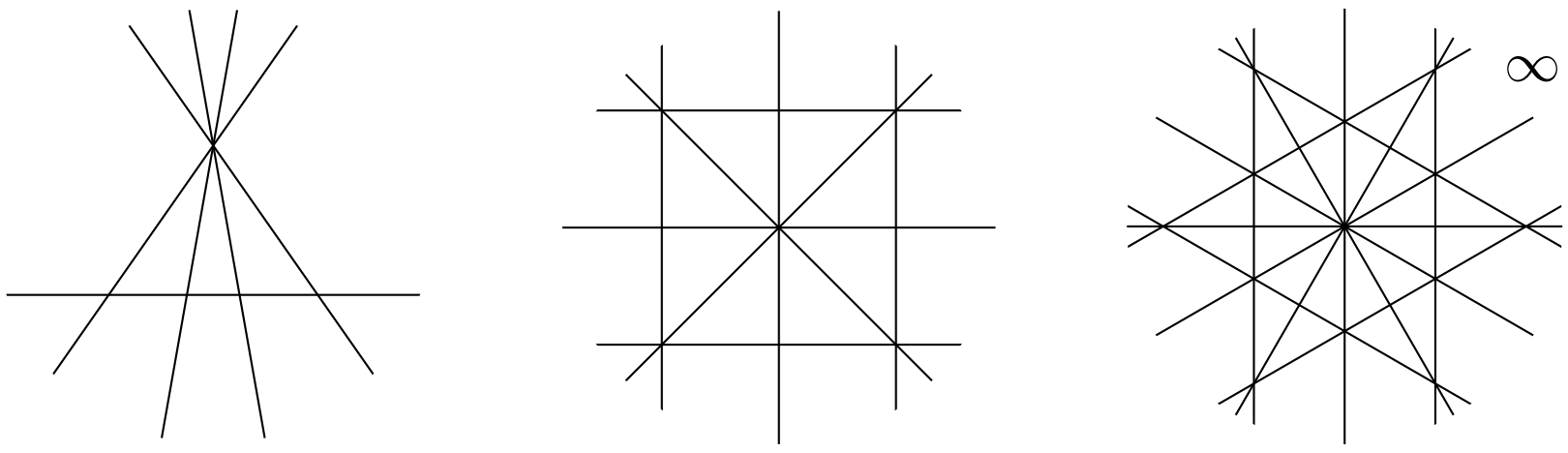
\begin{figure}[ht]
\centering
\begin{tikzpicture}[scale=0.85]
  \clip (0,0.55) circle (1.75);
  \draw (-2,0) -- (2,0);
  \foreach \a in {55,80,100,125} \draw (0,1.2) ++(\a:-3) -- ++(\a:6);
\end{tikzpicture}
\qquad
\begin{tikzpicture}[scale=0.8]
  \clip (0,0) circle (1.85);
  \foreach \t in {0,90,180,270} \draw[rotate=\t] (1,-2) -- (1,2);
  \foreach \t in {0,45,90,135} \draw[rotate=\t] (-2,0) -- (2,0);
\end{tikzpicture}
\qquad
\begin{tikzpicture}[scale=0.62]
  \begin{scope}
    \clip (0,0) circle (2.4);
    \foreach \t in {0,60,...,300} \draw[rotate=\t] (1,-3) -- (1,3);
    \foreach \t in {0,30,...,150} \draw[rotate=\t] (-3,0) -- (3,0);
  \end{scope}
  \node at (40:2.7) {\(\infty\)};
\end{tikzpicture}
\caption{Line arrangements \(\cA(5,0)\in\mathcal R(0)\), \(\cA(8,1)\in\mathcal R(1)\)  and  \(\cA(13,1)\in\mathcal R(2)\) (cf.\ \cite{grunbaum}). The symbol \(\infty\) indicates that  \(\cA(13,1)\) contains also the line at infinity.}
\label{fig:families}
\end{figure}

All other simplicial line arrangements are called {\it sporadic.} Their classification remains open. 
We quote Gr\"unbaum \cite{grunbaum}: ``Sporadic arrangements are rather mysterious. There is no known explanation why the
ones that exist do exist, or why others do not. In particular, there is no known explanation
for the observation that no sporadic simplicial arrangement found so far has more than 37
lines.''

It is not even known whether there are only finitely many combinatorial classes of sporadic simplicial line arrangements.
Recent progress in this direction was made by Panov and Tahar \cite{PanovTahar}, who proved the following result. 

\begin{theorem}[{\cite[Theorem~1.5]{PanovTahar}}]\label{thm:PT}
For every constant \(K>0\), there are only finitely many sporadic combinatorial classes of simplicial arrangements with at most \(Kn\) double points, where \(n\) is the number of lines. 
\end{theorem}

The following arguments from \cite[\S12.2, proof of Proposition~12.3]{dBPV} show that only finitely many members of the infinite families are realisable by irreducible \(\vee\)-systems.
Note that that the family $\mathcal R(0)$ consists precisely of the line arrangements of the reducible \(\vee\)-systems.

\begin{lemma}\label{lem:infinite-families}
Among the infinite families of simplicial line arrangements $\mathcal R(1)$ and $\mathcal R(2)$, only  \(\cA(2m,1)\in\mathcal R(1)\) with \(m=3,4\) and \(\cA(4m+1,1)\in\mathcal R(2)\) with \(m=2,3\) admit weights satisfying the relations \eqref{eq:squared-length-linear}--\eqref{eq:squared-length-inequalities}.
\end{lemma}

\begin{proof}
We use the rows of \(Ca=\mathbf1\) in \eqref{eq:squared-length-linear}, without assuming any symmetry of the weights.

For a near-pencil \(\cA(n,0)\in\mathcal R(0)\) with \(n\geq4\), label the concurrent lines \(L_1,\ldots,L_{n-1}\). The row corresponding to any of these lines gives \(a_n=1\), contrary to \eqref{eq:squared-length-inequalities}. For \(n=3\), the equations give \(a_1=a_2=a_3=1\), with the same contradiction.

For \(\cA(2m,1)\) with \(m\geq5\), the sides are tangent to the incircle, so no three sides concur. Reflection in a symmetry axis pairs the sides except those whose midpoints lie on it. Thus every pair of sides meets at a triple point on an axis, including parallel pairs at infinity; the only double points are side midpoints. Each side \(s\) contains \(m-1\) multiple points and one double point, on its midpoint axis \(h_s\). If \(d(h)\in\{0,1,2\}\) counts the side midpoints on an axis \(h\), that axis contains the centre and \((m-d(h))/2\) further multiple points. The rows corresponding to a side \(s\) and an axis \(h\) are
\begin{equation}\label{eq:polygon-rows}
(m-2)a_s+a_{h_s}=1,
\qquad
\frac{m-d(h)}2a_h+\sum_{s:\,h_s=h}a_s=1.
\end{equation}
Eliminating \(a_s=(1-a_{h_s})/(m-2)\) from \eqref{eq:polygon-rows} yields
\begin{equation}\label{eq:polygon-axis-factor}
\bigl(m-2-d(h)\bigr)\bigl(ma_h-2\bigr)=0.
\end{equation}
Since \(m\geq5\), \eqref{eq:polygon-axis-factor} gives \(a_h=2/m\) for every axis. Their total weight at the centre is \(2\), contrary to \eqref{eq:squared-length-inequalities}.

For \(\cA(4m+1,1)\) with \(m\geq4\), start with the sides and axes of a regular \(2m\)-gon and give the added line \(L_\infty\) weight \(c>0\). Exactly \(m\) axes are parallel to sides. At infinity, adjoining \(L_\infty\) turns their triple points with opposite sides into quadruple points and creates a double point on each of the other \(m\) axes. The side rows of \(Ca=\mathbf1\) are unchanged, while each nonparallel-axis row gains the term \(c\). For each of the \(m\) nonparallel axes \(h\), let \(d(h)\in\{0,2\}\) count its side midpoints. Substituting the side weights \(a_s=(1-a_{h_s})/(2m-2)\) into the row for \(h\) gives
\begin{equation}\label{eq:nonparallel-axis-weight}
a_h=\frac1m-
\frac{(m-1)c}{m\bigl(m-1-d(h)/2\bigr)}.
\end{equation}
Since \(m\geq4\) and \(d(h)\leq2\), we have \(m-1-d(h)/2>1\). Hence \eqref{eq:nonparallel-axis-weight} implies
\begin{equation}\label{eq:nonparallel-axis-bound}
a_h>\frac{1-(m-1)c}{m}.
\end{equation}
The \(L_\infty\)-row of \eqref{eq:squared-length-linear} is
\begin{equation}\label{eq:infinity-row}
(m-1)c+\sum_{h\text{ nonparallel}}a_h=1.
\end{equation}
Summing \eqref{eq:nonparallel-axis-bound} over the \(m\) nonparallel axes contradicts \eqref{eq:infinity-row}.

The remaining arrangements \(\cA(6,1), \cA(8,1)\in\mathcal R(1)\) and \(\cA(9,1), \cA(13,1)\in\mathcal R(2)\) (shown on Fig. 2) are realisable by the \(\vee\)-systems from the catalogue \cite{SV} of type $A_3, (E_6,A_3), B_3, G_3$ respectively (see \cite[Appendix~A]{dBPV}).
\end{proof}

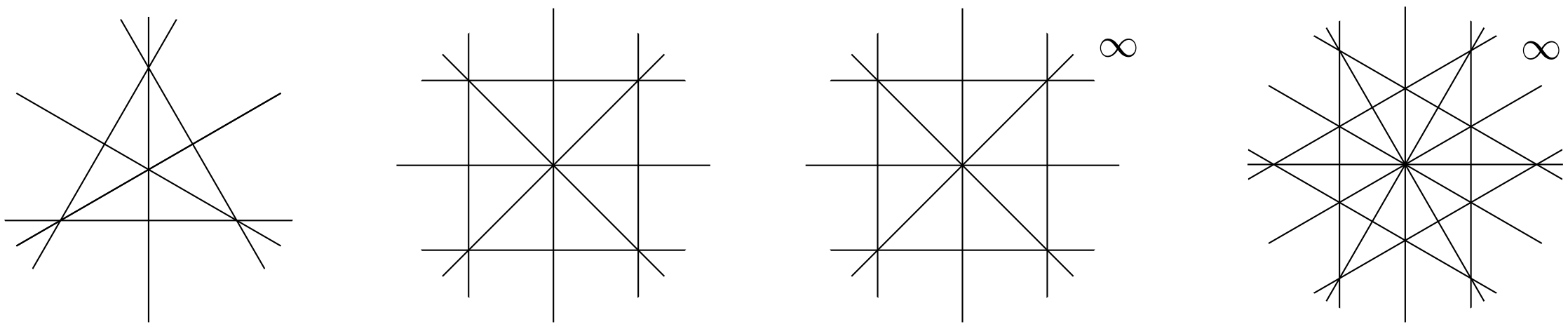
\begin{figure}[ht]
\begin{tikzpicture}[scale=0.6]
  \begin{scope}
    \clip (0,0) circle (2.4);
  \foreach \t in {30,150,...,270} \draw[rotate=\t] (0.8,-4) -- (0.8,4);
    \foreach \t in {30,90,...,210} \draw[rotate=\t] (-3,0) -- (3,0);
 \end{scope}
  \end{tikzpicture}
  \qquad
\begin{tikzpicture}[scale=0.8]
\begin{scope}
  \clip (0,0) circle (1.85);
  \foreach \t in {0,90,180,270} \draw[rotate=\t] (1,-2) -- (1,2);
  \foreach \t in {0,45,90,135} \draw[rotate=\t] (-2,0) -- (2,0);
    \end{scope}
\end{tikzpicture}
\qquad
\begin{tikzpicture}[scale=0.8]
\begin{scope}
  \clip (0,0) circle (1.85);
  \foreach \t in {0,90,180,270} \draw[rotate=\t] (1,-2) -- (1,2);
  \foreach \t in {0,45,90,135} \draw[rotate=\t] (-2,0) -- (2,0);
    \end{scope}
\node at (37:2.3) {\(\infty\)};
    \end{tikzpicture}
\qquad    
\begin{tikzpicture}[scale=0.62]
  \begin{scope}
    \clip (0,0) circle (2.4);
    \foreach \t in {0,60,...,300} \draw[rotate=\t] (1,-3) -- (1,3);
    \foreach \t in {0,30,...,150} \draw[rotate=\t] (-3,0) -- (3,0);
  \end{scope}
  \node at (40:2.7) {\(\infty\)};
\end{tikzpicture}
\caption{Line arrangements from families \(\mathcal R(1)\) and \(\mathcal R(2)\) realisable by the \(\vee\)-systems. }
\label{fig:families}
\end{figure}

\begin{proof}[Proof of Theorem~\ref{prop:finite-matroids}]
Let \(\cA\) be an irreducible rank-three \(\vee\)-system and let \(\Delta_{\cA}\) be its associated line arrangement. 
By  \cite[Theorem~1.6]{dBPV} \(\Delta_{\cA}\) is simplicial and 
by Proposition~\ref{prop:t2-bound}
\[t_2<3n-3.\]
We can apply now Theorem~\ref{thm:PT} of Panov and Tahar to claim that there are only finitely many sporadic combinatorial classes realisable by the \(\vee\)-systems. 
  Lemma~\ref{lem:infinite-families} in combination with Theorem~\ref{prop:dBPV-squared-lengths} says that among the three infinite families there are only 4 line arrangements realisable by the irreducible \(\vee\)-systems. 
  
  Thus, there are only finitely many combinatorial classes of \(\Delta_{\cA}\), and hence, by
Proposition~\ref{lem:combinatorial-matroid}, there are only finitely many isomorphism classes of \(M(\cA)\).
\end{proof}

\section{\texorpdfstring{{Infinitesimal rigidity in rank three}}{Infinitesimal rigidity in rank three}}\label{sec:rigidity}

The rigidity of the \(\vee\)-systems was discussed in \cite{SV}, where it was shown that all known rank-three  irreducible \(\vee\)-systems are infinitesimally projectively rigid (see Thm. 5 in \cite{SV}).
We will prove that this is true in general. Note that for the reducible  \(\vee\)-systems this is not true, since any rank-two system satisfies the  \(\vee\)-conditions.

Fix a labelling \(\cA=\{\alpha_1,\ldots,\alpha_n\}\) of a simple spanning vector configuration. Let \(M=M(\cA)\) be the vector matroid of \(\cA\) with set of bases \(\mathcal B(M)\), and write \(A=(\alpha_1\ \cdots\ \alpha_n)\in\R^{3\times n}\).
For each triple \(I=\{i,j,k\}\subset[n]\), define the determinant polynomial \(\delta_I:\R^{3\times n}\to\R\) by
\[
\delta_I(B)=\det(\beta_i,\beta_j,\beta_k),
\qquad B=(\beta_1\ \cdots\ \beta_n).
\]
The affine real algebraic set
\[
X(M)=\{B\in\R^{3\times n}:
\delta_I(B)=0\text{ for every }I\notin\mathcal B(M)\}
\]
consists of matrices satisfying the prescribed dependencies of \(M\), possibly with additional ones. At \(A\in X(M)\), set
\[
\mathcal D_A=\bigcap_{I\notin\mathcal B(M)}\ker(d\delta_I)_A.
\]
Thus \(\mathcal D_A\) is the linear space of matrices \(V=(v_1\ \cdots\ v_n)\) for which the derivatives of \(\delta_I(A+sV)\) vanish at \(s=0\) for all non-bases \(I\). 

\begin{theorem}\label{thm:rigidity}
Let \(\cA\) be an irreducible Euclidean \(\vee\)-system and let \(V=(v_1\ \cdots\ v_n)\in\mathcal D_A\). Then there exist \(U\in\operatorname{End}(\R^3)\) and \(c_1,\ldots,c_n\in\R\) such that
\[
v_i=U\alpha_i+c_i\alpha_i,\qquad i=1,\ldots,n.
\]
\end{theorem}

The conclusion means that the first-order deformation is induced by a single linear transformation of \(\R^3\) and individual rescalings of the vectors.

We will split the proof of Theorem~\ref{thm:rigidity} into several steps.

\subsection{Infinitesimal deformations of multiple flats}

For each multiple flat \(F\), choose a unit normal \(n_F\) to \(E_F\).

\begin{lemma}\label{lem:rank-two-tangent}
For a multiple flat \(F\), the equations
\((d\delta_I)_A(V)=0\) for all triples \(I\subset F\)
hold if and only if there exists \(u_F\in E_F\) such that
\begin{equation}\label{eq:uF}
(v_j,n_F)=(u_F,\alpha_j)\qquad  \forall \, j\in F.	
\end{equation}

\end{lemma}

\begin{proof}
Choose \(a,b\in F\) such that \(\alpha_a,\alpha_b\) are linearly
independent, and write \(\alpha_j(s)=\alpha_j+sv_j\).
Let \(n_F(s)\) be a smooth unit normal to the plane spanned by
\(\alpha_a(s),\alpha_b(s)\), with \(n_F(0)=n_F\).
Since \(n_F(s)\) has unit length, \(n_F'(0)\in E_F\).

For every \(j\in F\),
\begin{equation}\label{eq:normal-velocity-flat}
\left.\frac{d}{ds}\right|_{s=0}
(\alpha_j(s),n_F(s))
=(v_j,n_F)+(\alpha_j,n_F'(0)).
\end{equation}
Since \(\alpha_a(s),\alpha_b(s)\) remain linearly independent,
all triple-determinant derivatives in \(F\) vanish if and only if
these derivatives vanish for every \(j\in F\).
In that case, \eqref{eq:uF} holds with \(u_F=-n_F'(0)\).

Conversely, suppose \eqref{eq:uF} holds for some \(u_F\in E_F\).
Differentiating
\((\alpha_a(s),n_F(s))=(\alpha_b(s),n_F(s))=0\)
and using \eqref{eq:uF} for \(j=a,b\), we obtain
\((u_F+n_F'(0),\alpha_a)=(u_F+n_F'(0),\alpha_b)=0\).
Since \(\alpha_a,\alpha_b\) span \(E_F\), this gives
\(u_F=-n_F'(0)\). Thus the derivatives in
\eqref{eq:normal-velocity-flat} vanish for every \(j\in F\),
and so do all triple-determinant derivatives.
\end{proof}

Every dependent triple spans a unique multiple flat, so Lemma~\ref{lem:rank-two-tangent} characterises \(\mathcal D_A\) by the normal velocities on the multiple flats.

\subsection{Orthogonal normalisation}\label{sec:orth-norm}

The deformations induced by ambient linear transformations and individual rescalings form the subspace
\begin{equation}\label{eq:trivial-deformations}
\mathcal T_A
=
\{UA+A\diag(c):U\in\operatorname{End}(\R^3),\ c\in\R^n\}.
\end{equation}
We have an inclusion of vector subspaces \(\mathcal T_A\subset\mathcal D_A\). To prove this we simply
apply Lemma~\ref{lem:rank-two-tangent} with \(u_F=P_FU^{\mathsf T}n_F\). Theorem~\ref{thm:rigidity} asserts that \(\mathcal D_A=\mathcal T_A\).

We equip \(\R^{3\times n}\) with the
Hilbert--Schmidt inner product
$
\langle H,K\rangle=\tr(HK^{\mathsf T}).
$
Because \(\mathcal T_A\subset\mathcal D_A\), to show that \(\mathcal T_A = \mathcal{D}_A\), it suffices to prove that \(\mathcal D_A\cap\mathcal T_A^\perp=\{0\}\).

The orthogonality condition is
\begin{equation}\label{eq:orthogonal-trivial}
V\perp\mathcal T_A
\quad\Longleftrightarrow\quad
VA^{\mathsf T}=0
\quad\text{and}\quad
(v_j,\alpha_j)=0\text{ for every }j.
\end{equation}
Indeed,
$
\langle V,UA\rangle=\tr(VA^{\mathsf T}U^{\mathsf T}),
\,\, 
\langle V,A\diag(c)\rangle=\sum_j c_j(v_j,\alpha_j).
$

\subsection{Vanishing of tangential deformations on rank-two flats}

Assume henceforth that \(\cA\) is an irreducible Euclidean \(\vee\)-system in \(\R^3\).
We retain the notation \(a_j,\cG_j,\sigma_j,D_j\) and \(\nu_F\) of Section~\ref{sec:linear-constraints}.
For \(V=(v_1\ \cdots\ v_n)\in\R^{3\times n}\) and a rank-two flat \(F\), set
\[
\Phi_F=\sum_{j\in F}\alpha_jv_j^{\mathsf T}.
\]
The image of \(\Phi_F\) lies in \(E_F\) and the restriction \(\Phi_F|_{E_F}\) records the tangential part of the deformation on \(F\).

For \(H,K\in\operatorname{End}(\R^3)\), we write
\(\langle H,K\rangle=\tr(HK^{\mathsf T})\) and
\(\|H\|^2=\langle H,H\rangle\).
The identities below are reminiscent of the variational characterisation of tight frames through the frame potential
\(\sum_{i,j}(\alpha_i,\alpha_j)^2=\|AA^{\mathsf T}\|^2\),
see \cite[Chapter~7]{Waldron}.

\begin{lemma}\label{lem:flat-norm}
For every \(V\in\R^{3\times n}\),
\begin{equation}\label{eq:global-local-norm}
\|VA^{\mathsf T}\|^2
=
\sum_{|F|\geq3}\|\Phi_F\|^2
-
\sum_j(\sigma_j-1)a_j|v_j|^2.
\end{equation}
\end{lemma}

\begin{proof}
For rank-one operators on \(\R^3\), we have
\(\langle\alpha t^{\mathsf T},\beta s^{\mathsf T}\rangle
=(\alpha,\beta)(t,s)\).
Consequently,
\begin{equation}\label{eq:global-norm-expansion}
\|VA^{\mathsf T}\|^2
=\sum_ja_j|v_j|^2
+\sum_{i\neq j}(\alpha_i,\alpha_j)(v_i,v_j).
\end{equation}
Every pair of distinct indices lies in a unique rank-two flat, and by (V3) we have \((\alpha_i,\alpha_j)=0\) if the flat containing \(i,j\) is double.
On the other hand, each index \(j\) belongs to \(\sigma_j\) multiple flats. Hence
\begin{equation}\label{eq:multiple-flat-norm-expansion}
\sum_{|F|\geq3}\|\Phi_F\|^2
=\sum_j\sigma_ja_j|v_j|^2
+\sum_{i\neq j}(\alpha_i,\alpha_j)(v_i,v_j).
\end{equation}
Subtracting \eqref{eq:global-norm-expansion} from \eqref{eq:multiple-flat-norm-expansion} and rearranging gives \eqref{eq:global-local-norm}.
\end{proof}

\begin{lemma}\label{lem:normal-components}
If \(V\in\mathcal D_A\), then for every multiple flat \(F\),
\begin{equation}\label{eq:normal-component}
|\Phi_Fn_F|^2=\nu_F\sum_{j\in F}(v_j,n_F)^2.
\end{equation}
Moreover, if \((v_j, \alpha_j) = 0\) for all \(j\), then
\begin{equation}\label{eq:normal-component-sum}
\sum_{|F|\geq3}|\Phi_Fn_F|^2
= \sum_j  (\sigma_j-1) a_j|v_j|^2
+ \sum_j \sum_{k\in D_j}(v_j,\alpha_k)^2
.
\end{equation}
\end{lemma}

\begin{proof}
By Lemma~\ref{lem:rank-two-tangent}, there is \(u_F\in E_F\) with
\((v_j,n_F)=(u_F,\alpha_j)\) for \(j\in F\). Using (V2),
\begin{equation}\label{eq:normal-frame-pair}
\Phi_Fn_F=\sum_{j\in F}(u_F,\alpha_j)\alpha_j=\nu_Fu_F,
\qquad
\sum_{j\in F}(v_j,n_F)^2=\nu_F|u_F|^2.
\end{equation}
These equalities give \eqref{eq:normal-component}.
Multiplying
\eqref{eq:star-scalar} by \(I\), subtracting \eqref{eq:star}, and using
\(n_Fn_F^{\mathsf T}=I-P_F\) gives
\begin{equation}\label{eq:normal-operator-identity}
\sum_{F\in\cG_j}\nu_Fn_Fn_F^{\mathsf T}
=
(\sigma_j-1)(a_jI-\alpha_j\alpha_j^{\mathsf T})
+\sum_{k\in D_j}\alpha_k\alpha_k^{\mathsf T}.
\end{equation}
Applying both sides of \eqref{eq:normal-operator-identity} to \(v_j\), taking their inner product with \(v_j\) and using that \((\alpha_j, v_j) = 0\), we obtain
\begin{equation}\label{eq:normal-scalar-identity}
\sum_{F\in\cG_j}\nu_F(v_j,n_F)^2
= (\sigma_j-1)a_j|v_j|^2 +\sum_{k\in D_j}(v_j,\alpha_k)^2.
\end{equation}
Summing \eqref{eq:normal-scalar-identity} over \(j\), reversing the summation order on the left-hand side, and applying \eqref{eq:normal-component} proves \eqref{eq:normal-component-sum}.
\end{proof}

\begin{proposition}\label{prop:local-matrix}
If \(V\in\mathcal D_A\cap\mathcal T_A^\perp\), then for every rank-two flat \(F\),
\begin{equation}\label{eq:local-matrix}
\Phi_F|_{E_F}=0.
\end{equation}
\end{proposition}

\begin{proof}
	By \eqref{eq:orthogonal-trivial}, the assumption
	\(V\in\mathcal T_A^\perp\) gives \(VA^{\mathsf T}=0\) and
	\((v_j,\alpha_j)=0\) for every \(j\). Together with
	\(V\in\mathcal D_A\), this allows us to apply
	\eqref{eq:normal-component-sum}.

	For each multiple flat \(F\), we use the Hilbert--Schmidt norm
	on \(\operatorname{End}(E_F)\). Since the image of \(\Phi_F\)
	lies in \(E_F\), the orthogonal decomposition
	\(\R^3=E_F\oplus\R n_F\) gives
	\begin{equation}\label{eq:flat-norm-splitting}
		\|\Phi_F\|^2
		=\|\Phi_F|_{E_F}\|^2+|\Phi_Fn_F|^2.
	\end{equation}
	Combining \eqref{eq:global-local-norm},
	\eqref{eq:normal-component-sum}, and
	\eqref{eq:flat-norm-splitting}, and using
	\(VA^{\mathsf T}=0\), we obtain
	\begin{equation}\label{eq:energy}
		0=\sum_{|F|\geq3}\|\Phi_F|_{E_F}\|^2
		+\sum_j\sum_{k\in D_j}(v_j,\alpha_k)^2.
	\end{equation}
	Since every term is nonnegative, \(\Phi_F|_{E_F}=0\)
	for every multiple flat.

	For a double flat \(F=\{i,j\}\), equation
	\eqref{eq:energy} gives
	\((v_i,\alpha_j)=(v_j,\alpha_i)=0\), while
	\eqref{eq:orthogonal-trivial} gives
	\((v_i,\alpha_i)=(v_j,\alpha_j)=0\).
	Hence \(\Phi_F\) annihilates both \(\alpha_i\) and
	\(\alpha_j\), which span \(E_F\).
\end{proof}

\subsection{From tangential vanishing to rigidity}

The following proposition gives a general vanishing criterion for infinitesimal deformations whose velocities are orthogonal to the corresponding vectors.

\begin{proposition}\label{prop:flat-rigidity}
Let \(\cA=\{\alpha_1,\ldots,\alpha_n\}\subset\R^3\) be a simple, spanning, irreducible vector configuration and let \(V=(v_1\ \cdots\ v_n)\in\R^{3\times n}\). Suppose that \((v_i,\alpha_i)=0\) for every \(i\) and that
\[
\Phi_F|_{E_F}=0
\qquad\text{for every rank-two flat }F,
\]
where \(\Phi_F=\sum_{i\in F}\alpha_i v_i^{\mathsf T}\). Then \(V=0\).
\end{proposition}

Fix \(\cA\) and \(V\) satisfying the hypotheses of the proposition, and put \(S=\{i:v_i\neq0\}\). We first show that if a rank-two flat \(F\) contains at most three indices in \(S\), then \(v_i\) is perpendicular to \(E_F\) for every \(i\in F\cap S\). We then use the incidence relations to find two such flats containing a common index in \(S\). Since the two planes are distinct, their normal lines have trivial intersection, giving a contradiction.

\begin{lemma}\label{lem:three-rank-one}
Let \(1\leq m\leq3\), let \(E\) be a two-dimensional Euclidean vector space, and let \(\alpha_1,\ldots,\alpha_m\in E\setminus\{0\}\) represent pairwise distinct projective points. If \(0\neq u_i\in E\cap\alpha_i^\perp\), then the rank-one operators \(\alpha_i u_i^{\mathsf T}\in\operatorname{End}(E)\), \(i=1,\ldots,m\), are linearly independent.
\end{lemma}

\begin{proof}
Choose an orientation of \(E\), and let \(J\) be rotation by \(\pi/2\). Write \(u_i=c_iJ\alpha_i\), with \(c_i\neq0\). Then
\begin{equation}\label{eq:rank-one-rotation}
\alpha_i u_i^{\mathsf T}
=c_i\alpha_i\alpha_i^{\mathsf T}J^{\mathsf T}.
\end{equation}
By \eqref{eq:rank-one-rotation}, independence is unchanged by the nonzero rescalings and the right multiplication by the invertible \(J^{\mathsf T}\). The matrices \(\alpha_i\alpha_i^{\mathsf T}\) represent points of the quadratic Veronese conic
\[
\RP^1\longrightarrow\mathbb P(\operatorname{Sym}^2E)\cong\RP^2,
\qquad [p:q]\longmapsto[p^2:pq:q^2].
\]
Three distinct points on a nonsingular conic are not collinear, so their representatives are linearly independent. The cases \(m=1,2\) follow by adjoining distinct points on the conic.
\end{proof}

\begin{lemma}\label{lem:low-active}
Let \(F\) be any rank-two flat. If \(1\leq|F\cap S|\leq3\), then
\begin{equation}\label{eq:normal-motion}
v_i\in E_F^\perp
\qquad\text{for every }i\in F\cap S.
\end{equation}
\end{lemma}

\begin{proof}
For \(i\in F\cap S\), let \(w_i=P_Fv_i\) be the tangential component. 
Since \((v_i,\alpha_i)=0\) for every \(i\), we have
\(w_i\in E_F\cap\alpha_i^\perp\). Moreover, the assumption
\(\Phi_F|_{E_F}=0\) gives
\begin{equation}\label{eq:active-tangential-sum}
\sum_{i\in F\cap S}\alpha_iw_i^{\mathsf T}=0.
\end{equation}
By Lemma~\ref{lem:three-rank-one}, the nonzero summands in \eqref{eq:active-tangential-sum} are linearly independent, so every \(w_i\) vanishes.
\end{proof}

\begin{lemma}\label{lem:active-flats}
Let \(\cA\) be a simple spanning irreducible rank-three vector configuration and let \(\varnothing\neq S\subset[n]\). Then there exist \(i\in S\) and distinct rank-two flats \(F_1,F_2\) with \(i \in F_1 \cap F_2\) such that \(1\leq|F_r\cap S|\leq3\) for \(r=1,2\).
\end{lemma}

\begin{proof}
If the vectors \(\{\alpha_i:i\in S\}\) span \(\R^3\), apply Proposition~\ref{lem:incidence} to their projectivisations. If \(S=\{i\}\), spanning of \(\cA\) supplies two distinct flats through \(i\).

Otherwise \(H=\Span\{\alpha_i:i\in S\}\) is a two-plane. Irreducibility supplies two vectors \(\alpha_b,\alpha_{b'}\) outside \(H\): with only one, the configuration would split as \(H\oplus\R\alpha_b\). Put \(K=\Span(\alpha_b,\alpha_{b'})\). Since \(K\neq H\), the intersection \(K\cap H\) is a line, and since \(\Span\{\alpha_i:i\in S\}=H\), some \(i\in S\) satisfies \(\alpha_i\notin K\). As \(\alpha_b,\alpha_{b'}\notin H\), both \(\Span(\alpha_i,\alpha_b)\) and \(\Span(\alpha_i,\alpha_{b'})\) meet \(H\) in \(\R\alpha_i\). These planes are distinct because \(\alpha_i\notin K\); hence their flats each meet \(S\) only at \(i\).
\end{proof}

\begin{proof}[Proof of Proposition~\ref{prop:flat-rigidity}]
Suppose \(V\neq0\). Lemma~\ref{lem:active-flats} gives \(i\in S\) and distinct flats \(F_1,F_2\ni i\) with \(1\leq|F_r\cap S|\leq3\). Lemma~\ref{lem:low-active} then gives \(v_i\in (E_{F_1})^\perp\cap (E_{F_2})^\perp=\{0\}\),
contrary to \(v_i \neq 0\) since \(i\in S\).
\end{proof}

 \subsection{Proof of the infinitesimal rigidity}

\begin{proof}[Proof of Theorem~\ref{thm:rigidity}]
Let \(V\in\mathcal D_A\cap\mathcal T_A^\perp\). By \eqref{eq:orthogonal-trivial}, we have \((v_i,\alpha_i)=0\) for every \(i\), while Proposition~\ref{prop:local-matrix} gives \(\Phi_F|_{E_F}=0\) for every rank-two flat. Proposition~\ref{prop:flat-rigidity} therefore gives \(V=0\). Since \(\mathcal T_A\subset\mathcal D_A\), this proves that \(\mathcal D_A=\mathcal T_A\), as required.
\end{proof}

\section{Realisation spaces and proof of the finiteness in rank three}

Let \(M\) be a simple rank-three matroid on \([n]\). Recall from Section~\ref{sec:rigidity} that \(X(M)\) consists of matrices satisfying \(\delta_I=0\) for every nonbasis triple \(I\subset[n]\). Let
\[
X^\circ(M)=\{B\in X(M):\delta_I(B)\neq0\text{ for every }I\in\mathcal B(M)\}.
\]
Then \(X^\circ(M)\) is a real semialgebraic subset of \(\R^{3\times n}\). Projectivising the columns gives the \emph{real projective realisation space} \(\cR_\R(M)\), whose points are labelled projective configurations with matroid \(M\). For the action
$
(g,c)\cdot A=gA\diag(c), \,\, (g,c) \in G=\GL(3,\R)\times(\R^\times)^n,
$
we have the identifications
$
\cR_\R(M)=X^\circ(M)/(\R^\times)^n,
\,\,
\cR_\R(M)/\PGL(3,\R)=X^\circ(M)/G.
$

\begin{definition}
A projective realisation represented by \(A\in X^\circ(M)\) is
\emph{infinitesimally rigid} if \(\mathcal D_A=\mathcal T_A\), where
\[
\mathcal D_A=\bigcap_{I\notin\mathcal B(M)}\ker(d\delta_I)_A,
\qquad
\mathcal T_A=\{UA+A\diag(c):U\in\operatorname{End}(\R^3),\ c\in\R^n\}.
\]
It is \emph{locally projectively rigid} if there is an open neighbourhood
\(U\) of \(A\) in \(\R^{3\times n}\) such that
\(U\cap X^\circ(M)=U\cap(G\cdot A)\).
\end{definition}

Both properties are invariant under projective transformations and
nonzero rescalings of the columns. For infinitesimal rigidity this follows
because \(V\mapsto gV\diag(c)\) carries \(\mathcal D_A\) and \(\mathcal T_A\)
to the corresponding spaces at \(gA\diag(c)\); each \(\delta_I\) is
multiplied by \(\det(g)\prod_{i\in I}c_i\).
For local projective rigidity it follows because the action preserves
\(X^\circ(M)\).

\begin{lemma}\label{lem:orbit-embedded}
Let \(A=(\alpha_1\ \cdots\ \alpha_n)\in\R^{3\times n}\) be a spanning
vector configuration. Then \(G\cdot A\) is a smooth embedded submanifold
of \(\R^{3\times n}\), with \(T_A(G\cdot A)=\mathcal T_A\).
\end{lemma}

\begin{proof}
Relabel so that \(\alpha_1,\alpha_2,\alpha_3\) form a basis, and write
\(\alpha_j=\sum_{r=1}^3d_{rj}\alpha_r\) for \(j\geq4\).
On the open set where the first three columns of
\(B=(\beta_1\ \cdots\ \beta_n)\) are independent, expressing the remaining
columns in that basis gives smooth coordinates
\((K,Z)\in\GL(3,\R)\times\R^{3\times(n-3)}\), where
\(K=(\beta_1\ \beta_2\ \beta_3)\) and
\(\beta_j=\sum_{r=1}^3z_{rj}\beta_r\).
In these coordinates \(G\cdot A=\GL(3,\R)\times\mathcal O\), where
\(\mathcal O\) consists of the matrices satisfying
\(z_{rj}=c_jc_r^{-1}d_{rj}\) for some \(c_i\in\R^\times\).

Let \(S=\{(r,j):d_{rj}\neq0\}\) and write
\(c_i=\varepsilon_i e^{u_i}\), where
\(\varepsilon_i\in\{-1,1\}\) and \(u_i\in\R\).
Then \(z_{rj}=\varepsilon_j\varepsilon_r e^{u_j-u_r}d_{rj}\),
so every matrix in \(\mathcal O\) has support \(S\).
The set of matrices with this support is diffeomorphic to
\(\{-1,1\}^S\times\R^S\), by taking the signs of
\(z_{rj}/d_{rj}\) and the logarithms of their absolute values.
Under this diffeomorphism, \(\mathcal O\) corresponds to
\(\Sigma\times L\), where
\(\Sigma=\{(\varepsilon_j\varepsilon_r)_{(r,j)\in S}:
\varepsilon_i\in\{-1,1\}\}\subset\{-1,1\}^S\)
is finite and
\(L=\{(u_j-u_r)_{(r,j)\in S}:u\in\R^n\}\subset\R^S\)
is a linear subspace.
Thus \(\mathcal O\) is embedded, and so is \(G\cdot A\).

Finally, variations of the \(c_i\) span the tangent directions
of \(L\), while variations of \(g\) independently give arbitrary
variations of \(K\). The differential of the orbit map therefore
surjects onto \(T_A(G\cdot A)\), and its image at the identity
is \(\mathcal T_A\).
\end{proof}

\begin{remark}
If \(A\) is irreducible, its stabiliser in \(G\) consists of
\((\lambda I,\lambda^{-1}(1,\ldots,1))\), with
\(\lambda\in\R^\times\): otherwise the eigenspaces of the stabilising
linear transformation would give a nontrivial direct sum decomposition
of \(A\). Consequently, \(G\cdot A\) is diffeomorphic to
\(\operatorname{SL}(3,\R)\times(\R^\times)^n\), so it has dimension \(n+8\)
and exactly \(2^n\) connected components. The corresponding projective
orbit is connected, since \(\PGL(3,\R)\) is connected.
\end{remark}

\begin{lemma}\label{lem:infinitesimal-to-local}
Let \(X\subset\R^N\) be an arbitrary subset and let \(O\subset X\)
be a smooth embedded \(d\)-dimensional submanifold of \(\R^N\).
Suppose that, at some \(x\in O\), there are smooth functions
\(f_1,\ldots,f_r\), defined near \(x\) and vanishing on \(X\), such that
$
\bigcap_{k=1}^r\ker(df_k)_x=T_xO.
$
Then \(X\) and \(O\) coincide in a neighbourhood of \(x\).
\end{lemma}

\begin{proof}
The hypothesis implies that the differentials \((df_k)_x\) span a
space of dimension \(N-d\). Choose \(N-d\) of the functions
whose differentials are linearly independent at \(x\).
By the implicit function theorem, their common zero set \(S\)
is a smooth \(d\)-dimensional submanifold near \(x\), with
\(T_xS=T_xO\). Since \(O\subset X\subset S\) near \(x\),
the inclusion \(O\hookrightarrow S\) is a local diffeomorphism
at \(x\). Hence \(O\) contains a neighbourhood of \(x\) in \(S\),
proving the claim.
\end{proof}

\begin{lemma}\label{lem:rigidity-local}
Let \(A\in X^\circ(M)\) be infinitesimally rigid. Then there is an
open neighbourhood \(U\) of \(A\) in \(\R^{3\times n}\) such that
\(U\cap X(M)=U\cap(G\cdot A)\). In particular, \(A\) is locally
projectively rigid.
\end{lemma}

\begin{proof}
By Lemma~\ref{lem:orbit-embedded}, \(O = G\cdot A\) is an embedded
submanifold with tangent space \(\mathcal T_A\) at \(A\).
The nonbasis triple determinants \(\delta_I\) vanish on
\(X(M)\), and their common differential kernel
is \(\mathcal D_A=\mathcal T_A\).
Lemma~\ref{lem:infinitesimal-to-local}, applied to \(O \subset X(M)\), gives the claimed local equality.
\end{proof}

\begin{corollary}\label{cor:local-vee-rigidity}
Let \(\cA = \{\alpha_1, \ldots, \alpha_n\}\) be an irreducible Euclidean \(\vee\)-system in \(\R^3\).
Then \(A = (\alpha_1 \cdots \alpha_n)\) is locally projectively rigid.
\end{corollary}

\begin{proof}
Theorem~\ref{thm:rigidity} gives infinitesimal rigidity, so
Lemma~\ref{lem:rigidity-local} applies.
\end{proof}

\begin{remark}
Fixing the matroid of a vector configuration does not, in general,
determine its projective equivalence class. For example, five points in
general position in \(\RP^2\) admit a two-dimensional family of
realisations modulo projective transformations.
By contrast, Corollary~\ref{cor:local-vee-rigidity} gives local projective rigidity
for irreducible Euclidean
\(\vee\)-systems.
This is distinct from the moduli problem studied in \cite{dBPV},
where the projective class is fixed and Euclidean \(\vee\)-systems within that class
are considered up to orthogonal projective equivalence.
That moduli space may have positive dimension.
\end{remark}

\begin{proposition}\label{prop:finite-realizations}
Let \(M\) be a simple realisable rank-three matroid. If every
real realisation of \(M\) is infinitesimally rigid, then
\(\cR_\R(M)/\PGL(3,\R)\) is finite.
\end{proposition}

\begin{proof}
By Lemma~\ref{lem:rigidity-local}, every \(G\)-orbit is open in
\(X^\circ(M)\). Each orbit is also closed, since its complement is the
union of the other open orbits. Thus every connected component of
\(X^\circ(M)\) lies in a single orbit. Since \(X^\circ(M)\) is
semialgebraic, it has finitely many connected components
\cite[Theorem~2.4.5]{BCR}, and hence there are finitely many orbits.
\end{proof}

\begin{proposition}\label{prop:matroid-admissibility}
Let \(M\) be a connected \(\vee\)-matroid. Then every real realisation
of \(M\) is projectively equivalent to a Euclidean \(\vee\)-system.
\end{proposition}

\begin{proof}
For any projective realisation of \(M\), \cite[Theorem~1.5]{dBPV}
identifies the squared-length vectors of Euclidean \(\vee\)-systems
in that projective class with \(\relint P(M)\cap\ker Q_M\),
where \(P(M)\subset\R^n\) is the base polytope of \(M\),
the convex hull of the indicator vectors of its bases,
and \(Q_M\) is the Hirzebruch quadratic form of \(M\)
\cite[Definition~3.2]{dBPV}. Both depend only on the matroid.
Since this set is nonempty for one realisation of a \(\vee\)-matroid,
it is nonempty for every realisation.
\end{proof}

\begin{corollary}\label{cor:vee-finite-realizations}
If \(M\) is a connected \(\vee\)-matroid, then
\(\cR_\R(M)/\PGL(3,\R)\) is finite.
\end{corollary}

\begin{proof}
By Proposition~\ref{prop:matroid-admissibility}, every realisation of
\(M\) is projectively equivalent to one arising from a Euclidean
\(\vee\)-system. Since \(M\) is connected, that \(\vee\)-system is
irreducible. Theorem~\ref{thm:rigidity} gives infinitesimal rigidity
at that representative, and projective invariance gives it at every
realisation. Proposition~\ref{prop:finite-realizations} applies.
\end{proof}

\begin{remark}
The \(H_3\) matroid illustrates the distinction between labelled and
unlabelled projective realisations.
In this case it is known \cite{EG,SV} that
\(\cR_\R(M(H_3))/\PGL(3,\R)\) consists of exactly two points,
corresponding to the two roots of the equation
\(x^2-x-1=0\).
These realisations are related by a matroid
automorphism, so they determine a single unlabelled projective
equivalence class.
\end{remark}

\begin{remark}
If \(M\) is the matroid of an irreducible simplicial line arrangement,
it is not known \cite[Open Problem~3.3]{Cuntz} whether
\(\cR_\R(M)/\PGL(3,\R)\) is finite.
Corollary~\ref{cor:vee-finite-realizations} answers this question
for the subclass of \(\vee\)-matroids.
\end{remark}

\subsection{\texorpdfstring{{Proof of the main theorem in rank three}}{Proof of the main theorem in rank three}}

\begin{proof}[Proof of Theorem~\ref{thm:main} for \(d=3\)]
By choosing the canonical form \eqref{GEC} as the Euclidean structure, we reduce to the Euclidean case. Infinitesimal projective rigidity was proved in Theorem~\ref{thm:rigidity}.
By Theorem~\ref{prop:finite-matroids}, only finitely many matroid isomorphism classes occur. Choose a labelled representative of each class. Each is a connected \(\vee\)-matroid, so Corollary~\ref{cor:vee-finite-realizations} gives finitely many labelled projective realisations. Every irreducible Euclidean \(\vee\)-system can be labelled to realise one of these representatives. Forgetting labels therefore gives finitely many projective equivalence classes.
\end{proof}

\begin{remark}
The rank-three argument does not give an explicit bound on the number of vectors. It remains open whether every irreducible rank-three Euclidean \(\vee\)-system belongs to the Schreiber--Veselov catalogue.
\end{remark}

\section{Extension to higher rank}\label{sec:higher-rank}

We now provide the proof of Theorem~\ref{thm:main} for all \(d\geq3\), splitting it again into several steps.

 Let \(N\) be the maximum number of vectors in an irreducible rank-three real \(\vee\)-system, which is finite by Theorem~\ref{prop:finite-matroids}.

\subsection{Subsystems and restrictions of \(\vee\)-systems}

Recall first the results about the subsystems and restrictions of the \(\vee\)-systems from \cite{FV1,FV2}.  

Let  $\mathcal A \subset V^*$ be a real  \(\vee\)-system, then 
the subset $\mathcal B \subset \mathcal A$ is called a {\it
subsystem} if $\mathcal{B}=\mathcal{A}\cap U$ for some vector subspace
$U\subset V^*$. 
For any subsystem $\mathcal{B}\subset \mathcal A$
define the subspace $W_\mathcal{B}\subset V$
as the intersection of hyperplanes
$
\beta(x)=0,\,\, \beta \in \mathcal{B}.
$
The corresponding {\it restriction} $\pi_\mathcal{B}(\mathcal{A})$ consists of the
non-zero restrictions of the covectors $\alpha\in \mathcal{A}$ on $W_\mathcal{B}$.
In the Euclidean version this corresponds to the orthogonal projection of $\mathcal{A}$ to the subspace $W_\mathcal{B}.$

The claim is that the class of the $\vee$-systems is closed under this operation \cite{FV1,FV2}.
We provide here the proof of this in the form we need.

\begin{lemma}\label{lem:higher-subsystems}
Let \(\cA\subset\R^d\) be a Euclidean \(\vee\)-system and let \(W\) be a subspace spanned by vectors of \(\cA\). If \(\cA\cap W\) is irreducible, a common rescaling of its vectors gives a Euclidean \(\vee\)-system in \(W\). If \(\cA\cap W\) is reducible, its irreducible components span mutually orthogonal subspaces.
\end{lemma}

\begin{proof}
Set \(S_W=\sum_{\beta\in\cA\cap W}\beta\beta^{\mathsf T}\). For any \(\alpha\in\cA\cap W\), partition the other vectors according to the two-planes they span with \(\alpha\). By (V2) and (V3), the sum over the other vectors in each such plane is proportional to \(\alpha\). Thus each vector in \(\cA\cap W\) is an eigenvector of \(S_W|_W\). If the configuration is irreducible, the orthogonal eigenspace decomposition must be trivial, so \(S_W|_W=\lambda I_W\) for some \(\lambda>0\). Rescaling by \(\lambda^{-1/2}\) gives (V1), while (V2) and (V3) are preserved. In the reducible case, two vectors in distinct irreducible components span a double flat and hence are orthogonal by (V3).
\end{proof}

\begin{lemma}\label{lem:higher-extension}
Every multiple rank-two flat of an irreducible Euclidean \(\vee\)-system of rank at least three is contained in an irreducible rank-three subsystem. In particular, every rank-two flat contains at most \(N\) vectors.
\end{lemma}

\begin{proof}
Let \(E\) be the plane of a multiple flat. By irreducibility, some \(\alpha\in\cA\cap E\) and \(\beta\in\cA\setminus E\) satisfy \((\alpha,\beta)\neq0\); otherwise the configuration splits over \(E\oplus E^\perp\). By (V3), the plane \(E'=\Span(\alpha,\beta)\) also contains at least three vectors. The two irreducible rank-two configurations \(\cA\cap E\) and \(\cA\cap E'\) share \(\alpha\) and span the three-dimensional subspace \(W=E+E'\). They must lie in the same irreducible component of \(\cA\cap W\), which is therefore irreducible. Lemma~\ref{lem:higher-subsystems} and the definition of \(N\) give \(|\cA\cap E|\leq N\). The bound for double flats is immediate.
\end{proof}

\begin{lemma}\label{lem:higher-restriction}
Suppose every rank-two flat of a Euclidean \(\vee\)-system \(\cA\) contains at most \(N\) vectors. For \(\alpha\in\cA\), let \(p\) be orthogonal projection onto \(\alpha^\perp\). Discard zero projections and combine proportional projected vectors into a single vector, preserving the sum of their rank-one operators. The resulting configuration \(\mathcal B\) is a Euclidean \(\vee\)-system, every rank-two flat of which contains at most \(N\) vectors.
\end{lemma}

\begin{proof}
Condition (V1) follows by projecting the identity \(\sum_{\beta\in\cA}\beta\beta^{\mathsf T}=I\) onto \(\alpha^\perp\). Let \(L\subset\alpha^\perp\) be a two-plane spanned by vectors of \(\mathcal B\) and set \(W=L\oplus\R\alpha\). Then \(\cA\cap W\) spans \(W\) and
\[
\sum_{\gamma\in\mathcal B\cap L}\gamma\gamma^{\mathsf T}
=pS_Wp|_L,
\qquad S_W=\sum_{\beta\in\cA\cap W}\beta\beta^{\mathsf T}.
\]
If \(\cA\cap W\) is irreducible, Lemma~\ref{lem:higher-subsystems} implies that this operator is scalar on \(L\). The same holds if \(\R\alpha\) is a rank-one component and the remaining component has rank two. In the other reducible cases the projected configuration consists of two orthogonal directions, since the components are mutually orthogonal. Thus (V2) and (V3) hold; a tight frame of two vectors in a two-plane necessarily consists of orthogonal vectors. This also gives a direct proof of the restriction property \cite{FV1,FV2} in the Euclidean case.

If \(\cA\cap W\) is irreducible, it contains at most \(N\) vectors. Otherwise its components have ranks \(2+1\) or \(1+1+1\), so it contains at most \(N+1\) vectors by hypothesis. Since the projection of \(\alpha\) is zero, \(|\mathcal B\cap L|\leq N\) in both cases.
\end{proof}

\begin{proposition}\label{prop:higher-bound}
Every irreducible real \(\vee\)-system \(\cA\) of rank \(d\geq3\) satisfies
 \[
|\cA|\leq N(d):=\sum_{k=0}^{d-1}(N-1)^k.
\]
In particular, only finitely many matroid isomorphism classes occur in each fixed rank.
\end{proposition}

\begin{proof}
By Lemma~\ref{lem:higher-extension}, every rank-two flat of the Euclidean normalisation contains at most \(N\) vectors. For the restriction in Lemma~\ref{lem:higher-restriction}, each vector of \(\mathcal B\) corresponds to a rank-two flat through \(\alpha\), so at most \(N-1\) vectors in \(\cA\setminus\{\alpha\}\) project onto its direction. Thus \(|\cA|\leq1+(N-1)|\mathcal B|\). The bound on the size of rank-two flats is preserved under restriction, even when the restricted system is reducible. Iterating down to rank one, where the simple configuration has one vector, gives the stated bound.
\end{proof}

\subsection{Infinitesimal rigidity}

 We extend now the analysis of the rank-three case in Section 6 to any rank $d\geq 3$.

\begin{theorem}\label{thm:higher-rigidity}
Every irreducible real \(\vee\)-system of rank \(d\geq3\) is infinitesimally projectively rigid.
\end{theorem}

\begin{proof}
We work with a Euclidean \(\vee\)-system \(\cA\subset\R^d\). Define \(\mathcal D_A\) and \(\mathcal T_A\) as in Section~\ref{sec:rigidity}, using determinants of \(d\) columns instead of triples and ambient linear transformations in \(\R^d\). As before, it suffices to consider \(V\in\mathcal D_A\cap\mathcal T_A^\perp\), so \(VA^{\mathsf T}=0\) and \((v_i,\alpha_i)=0\) for every \(i\).

For every multiple flat \(F\), there exists a linear map \(L_F:E_F\to E_F^\perp\) such that \(P_{E_F^\perp}v_j=L_F\alpha_j\) for \(j\in F\). Indeed, choose independent \(\alpha_a,\alpha_b\in E_F\), extend them to a basis from \(\cA\), and write \(\alpha_j=x_j\alpha_a+y_j\alpha_b\). For \(j\notin\{a,b\}\), differentiating the nonbasis determinants obtained by replacing each complementary basis vector in turn by \(\alpha_j\) shows that \(v_j-x_jv_a-y_jv_b\in E_F\). This proves the assertion by defining \(L_F\) on \(\alpha_a,\alpha_b\).

For \(\Phi_F=\sum_{j\in F}\alpha_jv_j^{\mathsf T}\), condition (V2) gives
$
\Phi_F|_{E_F^\perp}=\nu_F L_F^{\mathsf T},
\,\, 
\sum_{j\in F}|P_{E_F^\perp}v_j|^2=\nu_F\|L_F\|^2,
$
and hence
$
\|\Phi_F|_{E_F^\perp}\|^2=\nu_F\sum_{j\in F}|P_{E_F^\perp}v_j|^2.
$
The identities \eqref{eq:star} and \eqref{eq:star-scalar} hold in arbitrary dimension, since their proof uses only (V1)--(V3). Subtracting the first from the second multiplied by \(I\), evaluating on \(v_j\) and summing gives
\[
\sum_{|F|\geq3}\|\Phi_F|_{E_F^\perp}\|^2
=\sum_j(\sigma_j-1)a_j|v_j|^2+\sum_j\sum_{k\in D_j}(v_j,\alpha_k)^2,
\]
where \(a_j=|\alpha_j|^2\), \(\sigma_j=|\cG_j|\) is the number of multiple flats containing \(j\), and \(D_j\) consists of the indices forming a double flat with \(j\). The norm expansion \eqref{eq:global-local-norm} also holds in arbitrary dimension, since each pair of distinct vectors belongs to a unique rank-two flat. Using \(VA^{\mathsf T}=0\) and splitting each \(\|\Phi_F\|^2\) into its contributions on \(E_F\) and \(E_F^\perp\), we obtain
\[
0=\sum_{|F|\geq3}\|\Phi_F|_{E_F}\|^2+\sum_j\sum_{k\in D_j}(v_j,\alpha_k)^2.
\]
Consequently \(\Phi_F|_{E_F}=0\) for all rank-two flats, including the double flats by the orthogonality conditions on the velocities.

Let \(F\) be a multiple flat and choose an irreducible rank-three subsystem \(\cA\cap W\) containing it by Lemma~\ref{lem:higher-extension}. For \(\alpha_i\in W\), set \(u_i=P_Wv_i\), where \(P_W\) is orthogonal projection onto \(W\). Then \((u_i,\alpha_i)=0\), and for every rank-two flat \(F'\) of this subsystem,
\[
\left.\sum_{i\in F'}\alpha_i u_i^{\mathsf T}\right|_{E_{F'}}=\Phi_{F'}|_{E_{F'}}=0.
\]
Here the flats of the subsystem are also flats of \(\cA\). Proposition~\ref{prop:flat-rigidity}, applied in \(W\), gives \(u_i=0\) for every \(\alpha_i\in W\). In particular \(v_i\perp E_F\) for every \(i\in F\). Together with the vanishing of \((v_i,\alpha_j)\) for double flats, this shows that every \(v_i\) is orthogonal to every vector of \(\cA\). Since \(\cA\) spans \(\R^d\), we have \(V=0\), as required.
\end{proof}

\subsection{Completion of the proof of Theorem~\ref{thm:main}}

By Proposition~\ref{prop:higher-bound} it suffices to consider a fixed connected matroid \(M\) of rank \(d\) on \([n], \, n\leq  N(d)\). Define \(X^\circ(M)\) and the action of \(G=\GL(d,\R)\times(\R^\times)^n\) as in rank three, using determinants of \(d\) columns. The proof of Lemma~\ref{lem:orbit-embedded} works with a basis of \(d\) vectors, so each orbit is an embedded submanifold with tangent space \(\mathcal T_A\). Since \(M\) is connected, the stabiliser consists of scalar transformations with compensating column rescalings; thus \(\dim\mathcal T_A=d^2+n-1\).

The subset of \(X^\circ(M)\) consisting of infinitesimally rigid realisations is semialgebraic: it is defined by the condition that the Jacobian of the nonbasis determinants has rank \(dn-d^2-n+1\). By Lemma~\ref{lem:infinitesimal-to-local}, each orbit in this subset is open, and hence closed, in the subset. Since a semialgebraic set has finitely many connected components \cite[Theorem~2.4.5]{BCR}, there are only finitely many such orbits. Theorem~\ref{thm:higher-rigidity} shows that all realisations of \(M\) arising from irreducible real \(\vee\)-systems belong to this subset. This proves that there is only finite number of projective classes of the irreducible real \(\vee\)-systems, which completes the proof of Theorem~\ref{thm:main}.

\section{Concluding remarks}

All known irreducible real \(\vee\)-systems \cite{FV1, FV2} are projectively equivalent to the Coxeter systems and their restrictions (see proof of Theorem 2 in \cite{FV3}). The importance of the restricted Coxeter hyperplane arrangements in topology was first emphasized by Orlik and Solomon \cite{OS}, who proved that the Poincare polynomial of the corresponding complexified complement is factorisable as a product of linear factors with integer coefficients. The simplest example of such arrangement, which is not Coxeter, consists of 7 planes in $\R^3$ given by $$x_1=0, \, x_2=0, \, x_3=0, \, x_1\pm x_2\pm x_3=0,$$ which is equivalent to certain 3D restriction of the Coxeter arrangement of type $D_6$ (see \cite{FV3}).

The restrictions of the Coxeter systems of types $A$ and $B$ are projectively equivalent to some Coxeter systems of the same type, while in the case of type $D$ we have also the {\it Zaslavsky arrangements} $D_n^k$ consisting of the hyperplanes $$x_i=0, \, i=1, \dots, k, \, 1 \leq k \leq n, \quad x_i\pm x_j=0, \, 1 \leq i < j \leq n,$$  see \cite{OT, Zaslavsky}.
The list of the \(\vee\)-systems coming as restrictions of the exceptional Coxeter systems consists of 43 families in dimensions 3 to 7 (without taking into account projective equivalences), which can be found in \cite{FV1}.

Whether there are more projective classes of the irreducible real \(\vee\)-systems is a big question. In \cite{FV3} it was conjectured that all the corresponding hyperplane arrangements are hereditary free in Saito's sense \cite{OT}. 

Note that for the complex Euclidean $\vee$-systems \cite{FV2} this is not true. A counterexample found in \cite{FV3} corresponds to the $\vee$-system of type $F_3(t)$ with $t^2=-\frac{1}{2}$, consisting of the following 10 vectors in $\mathbb C^3$
$$\mathcal A=\{e_1 \pm e_2,\, e_1 \pm e_3,\, e_2 \pm e_3, \, i(e_1\pm e_2 \pm e_3)\}.$$
The corresponding Poincar\'e polynomial
$P_{\mathcal A}(t)=(1+t)(1+9t+26t^2)$
is not factorizable, so by Terao's theorem \cite{OT} the arrangement is not free (and thus is not combinatorially equivalent to any Coxeter restriction). This shows that our assumption of reality of the \(\vee\)-systems might be essential.

\section*{Acknowledgements}
We are grateful to Misha Feigin and Dmitri Panov for many years of fruitful discussions.
ChatGPT and Claude were used to assist with mathematical arguments and exposition.

\bigskip
\noindent Department of Mathematical Sciences, Loughborough University, Loughborough, Leicestershire LE11 3TU, United Kingdom

\smallskip
\noindent\textit{Email addresses:} \texttt{M.De-Borbon@lboro.ac.uk}, \texttt{A.P.Veselov@lboro.ac.uk}

\end{document}